\documentclass[twocolumn,aps,superscriptaddress,prl,amsmath,amssymb,showpacs]{revtex4-2}

\usepackage{graphicx}
\usepackage{xcolor}
\usepackage{times}
\usepackage{amsmath}
\usepackage{amssymb}
\usepackage{units}
\usepackage[normalem]{ulem}

\usepackage{natbib,hyperref}

\usepackage{float}
\usepackage{stmaryrd} 

\newcommand{\ea}{\textit{et al.}}

\newcommand{\phiG}{$\phi_{\Gamma}$}

\newcommand{\equalcontrib}{\thanks{These authors contributed equally to this work.}}

\begin{document}
\preprint{0}

\title{Moiré valence band replicas extending over the entire Brillouin zone of WSe$_2$/WS$_2$}

\author{Gianmarco Gatti}
\equalcontrib
 \affiliation{Department of Quantum Matter Physics, University of Geneva, 24 Quai Ernest-Ansermet, 1211 Geneva, Switzerland}
 \affiliation{Geneva Quantum Center, University of Geneva, 1211 Geneva, Switzerland}

\author{Dario Rossi} 
\equalcontrib
\affiliation{Department of Quantum Matter Physics, University of Geneva, 24 Quai Ernest-Ansermet, 1211 Geneva, Switzerland}
\affiliation{Geneva Quantum Center, University of Geneva, 1211 Geneva, Switzerland}

\author{Julia Issing} 
\equalcontrib
\affiliation{Department of Quantum Matter Physics, University of Geneva, 24 Quai Ernest-Ansermet, 1211 Geneva, Switzerland}
\affiliation{Geneva Quantum Center, University of Geneva, 1211 Geneva, Switzerland}

\author{Michael Straub} 
\affiliation{Department of Quantum Matter Physics, University of Geneva, 24 Quai Ernest-Ansermet, 1211 Geneva, Switzerland} 
\affiliation{Geneva Quantum Center, University of Geneva, 1211 Geneva, Switzerland}

\author{Salony Mandloi} 
\affiliation{Department of Quantum Matter Physics, University of Geneva, 24 Quai Ernest-Ansermet, 1211 Geneva, Switzerland} 
\affiliation{Geneva Quantum Center, University of Geneva, 1211 Geneva, Switzerland}

\author{Yann Alexanian} 
\affiliation{Department of Quantum Matter Physics, University of Geneva, 24 Quai Ernest-Ansermet, 1211 Geneva, Switzerland} 
\affiliation{Geneva Quantum Center, University of Geneva, 1211 Geneva, Switzerland}

\author{Peter Neu} 
\affiliation{Huygens-Kamerlingh Onnes Laboratory, Leiden Institute of Physics, Leiden University, Leiden, The Netherlands} 

\author{Sense Jan van der Molen } 
\affiliation{Huygens-Kamerlingh Onnes Laboratory, Leiden Institute of Physics, Leiden University, Leiden, The Netherlands} 

\author{Timur K. Kim} 
\affiliation{Diamond Light Source, Harwell Campus, Didcot, OX11 0DE, United Kingdom} 

\author{Matthew D. Watson} 
\affiliation{Diamond Light Source, Harwell Campus, Didcot, OX11 0DE, United Kingdom} 

\author{Cephise Cacho} 
\affiliation{Diamond Light Source, Harwell Campus, Didcot, OX11 0DE, United Kingdom} 

\author{Ignacio Guti\'errez-Lezama} 
\affiliation{Department of Quantum Matter Physics, University of Geneva, 24 Quai Ernest-Ansermet, 1211 Geneva, Switzerland} 
\affiliation{Geneva Quantum Center, University of Geneva, 1211 Geneva, Switzerland}
\affiliation{Group of Applied Physics, University of Geneva, 24 Quai Ernest Ansermet, CH-1211 Geneva, Switzerland}

\author{Alberto Morpurgo} 
\affiliation{Department of Quantum Matter Physics, University of Geneva, 24 Quai Ernest-Ansermet, 1211 Geneva, Switzerland} 
\affiliation{Geneva Quantum Center, University of Geneva, 1211 Geneva, Switzerland}
\affiliation{Group of Applied Physics, University of Geneva, 24 Quai Ernest Ansermet, CH-1211 Geneva, Switzerland}

\author{Anna Tamai} 
\affiliation{Department of Quantum Matter Physics, University of Geneva, 24 Quai Ernest-Ansermet, 1211 Geneva, Switzerland} 
\affiliation{Geneva Quantum Center, University of Geneva, 1211 Geneva, Switzerland}

\author{Louk Rademaker} 
\affiliation{Department of Quantum Matter Physics, University of Geneva, 24 Quai Ernest-Ansermet, 1211 Geneva, Switzerland}
\affiliation{Geneva Quantum Center, University of Geneva, 1211 Geneva, Switzerland}
\affiliation{Lorentz Institute for Theoretical Physics, Leiden University, PO Box 9506, 2300 Leiden, The Netherlands}

\author{Felix Baumberger}
\affiliation{Department of Quantum Matter Physics, University of Geneva, 24 Quai Ernest-Ansermet, 1211 Geneva, Switzerland} 
\affiliation{Geneva Quantum Center, University of Geneva, 1211 Geneva, Switzerland}
\affiliation{Swiss Light Source, Paul Scherrer Institute, CH-5232 Villigen, Switzerland}

\date{\today}

\begin{abstract}
We report a combined experimental and theoretical investigation of the electronic structure of WSe$_2$/WS$_2$ heterobilayers with twist angles of 1.8$^{\circ}$ and 2.8$^{\circ}$. Using $\mu$-focused ARPES, we resolve replicas of the interlayer hybridized $\Gamma$ valley and of the WSe$_2$-derived K-valley at the top of the valence band.
We show how the seemingly irregular momentum-space locations of these features derive from the periodicity and orientation of the emergent moir\'e superlattice determined from independent $\mu$-LEED experiments.
We introduce a multi-orbital, tight-binding continuum model which simultaneously reproduces the moiré bands in both valleys. A quantitative analysis based on this model reveals a $\Gamma$-valley moiré potential $\sim 10$~meV, significantly smaller than in twisted WSe$_2$ homobilayers.
These results pave the way for an increasingly quantitative description of semiconductor moiré systems.

\end{abstract}

\maketitle

\begin{figure*}[t]
  \centering   \includegraphics[width=1\textwidth]{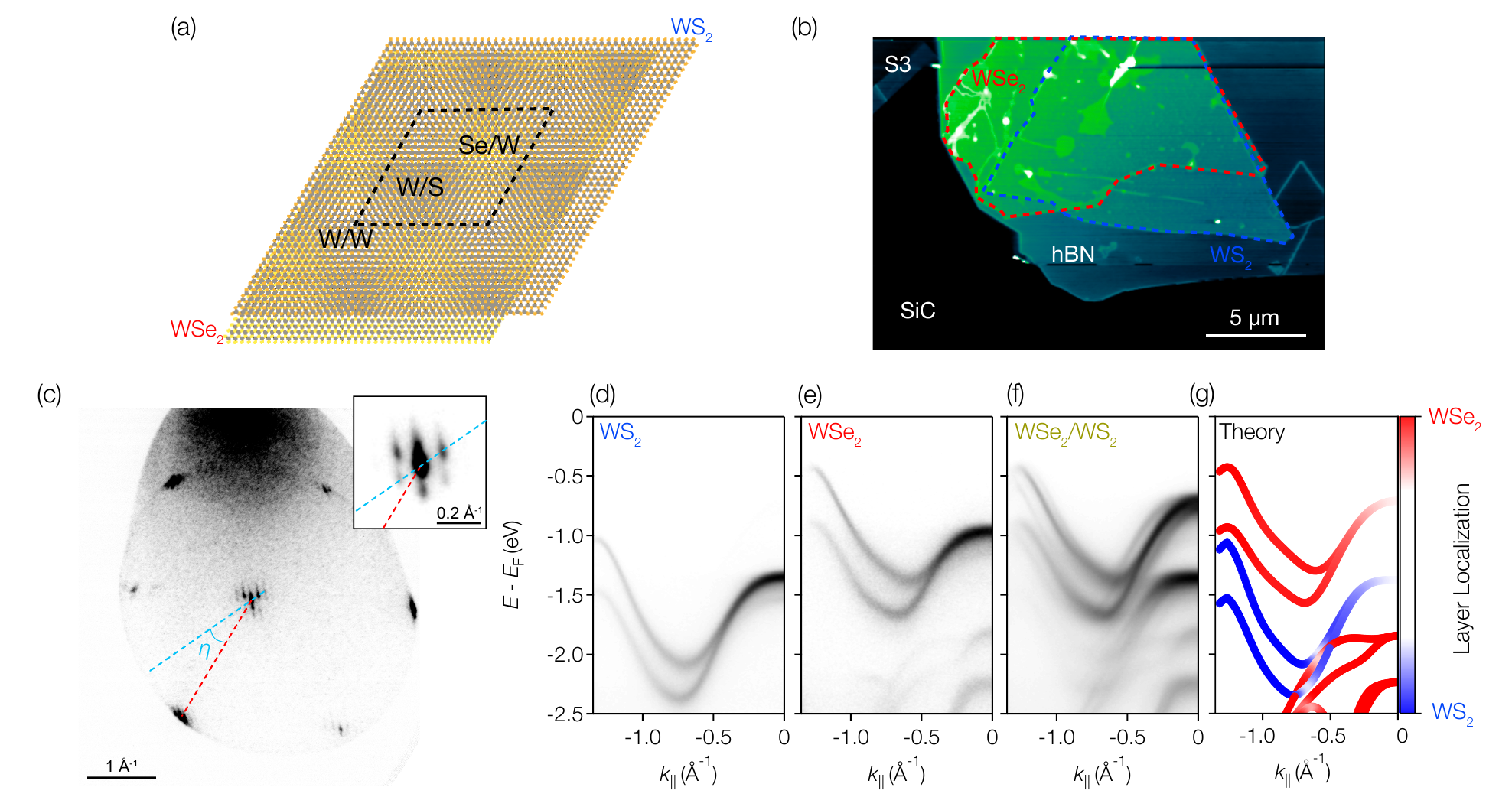}
  \caption[didascalia]{
  (a) Schematic of WSe$_2$/WS$_2$ near parallel-stacking. The moiré unit cell and high-symmetry stackings are indicated.
  (b) AFM surface topography of sample S3. The WSe$_2$ and WS$_2$ layers are marked with dashed lines.
  (c) $\mu$LEED diffraction patterns measured on the WSe$_2$/WS$_2$ heterobilayer sample S3 with an incident beam energy of 30~eV. The inset shows the $(0,0)$ spot acquired with a smaller illumination aperture (see Supplementary Material).
  The relative orientation of atomic and superlattice spots directly gives the orientation $\eta$ of the mini-BZ.
  (d-f) ARPES spectra of the topmost valence states along the K-$\Gamma$. 
  (g) Tight-binding band structure of a homogeneous WSe$_2$/WS$_2$ bilayer (without moiré superlattice).
  Layer projections are indicated with colors.
 }
  \label{fig1}
\end{figure*}

Moir\'e superlattices of semiconducting transition metal dichalcogenides (TMD) bilayers emerged as tunable platforms to study quantum phases in two dimensions (2D) \cite{Mak:2022aa,Li:2026aa,Li:2026ab,Wang:2020aa,Ghiotto:2021aa,Xia:2025aa,Guo:2025aa,Li:2024aa}.
WSe$_2$/WS$_2$ heterobilayers are a prominent example. Originally proposed as simulators of the single-band Hubbard model \cite{Wu:2018aa}, they were subsequently shown to host correlated insulating states at integer and fractional filling of the moir\'e bands \cite{Regan:2020aa,Huang:2021aa,Li:2021ac,Tang:2020aa,Xu:2020aa,Li:2021aa}. 
Correlated bosonic-fermionic mixtures in WSe$_2$/WS$_2$ heterobilayers were studied by gate-tuning of the carrier densities while optically injecting excitons~\cite{Xiong:2023aa}.
Other moiré bilayers such as twisted WSe$_2$ or MoTe$_2$ that are chemically and structurally similar to WSe$_2$/WS$_2$ show remarkably different phase diagrams \cite{Xia:2026aa,Sun:2026aa}, suggesting that subtle differences in their bare band structures may be sufficient to tip the balance between competing interactions.
Evaluating precisely this interplay from a theoretical point of view poses significant challenges not only for the correct description of the correlated ground states \cite{Kim:2025aa,fischer_theory_2025}, but already when modeling the moir\'e electronic structure at the non-interacting level.

In continuum models, super lattice effects are parametrized by an effective moiré potential, typically obtained from fits to large scale density functional theory (DFT) calculations.
Continuum models are often adopted as an established description of the non-interacting electronic structure, although testing their robustness remains challenging, and
experimental evidence of their accuracy remains scarce.
DFT calculations find a high sensitivity of the band structure to structural relaxation within the moiré unit cell~\cite{Li:2021aa,hhdc-yb5s, Zhang:2020ab,Wu:2017aa,Wu:2018ab,Wu:2018aa}. However, quantitative tests of the structure-property relation remain out-of-reach. Structure determination of moiré systems from experiment is still in its infancy and thus far cannot provide sufficient detail and precision.
Moreover, many DFT calculations assume free-standing layers, whose atomic and electronic structure may differ from the encapsulated moiré systems studied experimentally.

Scanning tunneling microscopy (STM) provides an estimate of the peak-to-peak moir\'e potential amplitude from the spatial variation of band edges observed in $dI/dV$ curves \cite{Shabani:2021aa}.
Moiré potentials were also estimated from STM topography maps, taken as a measure of the interlayer hybridization due to out-of-plane lattice reconstructions \cite{Li:2021ab}.
Angle resolved photoemission (ARPES) experiments directly probe the momentum resolved single particle spectral function.
In the partially occupied moiré bands of twisted bilayer graphene or gated TMDs, the spectral function is expected to be dominated by correlation effects~\cite{Rai2024,Ryee2026}. 
In contrast, in the fully occupied valence bands of un-gated TMD moiré systems, correlation effects are weak and the ARPES measured spectral function may be interpreted as an approximation of the bare band structure.
This renders ARPES uniquely powerful to test band structure calculations for semiconductor moiré systems.
However, preparing moiré super lattices with high structural coherence over micrometers (the typical experimental spatial resolution) in sample designs compatible with ARPES proved challenging.
Experiments on twisted WSe$_2$ revealed moiré replicas and an isolated flat band, permitting a quantitative estimate of the moiré potential~\cite{Gatti:2023aa,Pei:2022aa}. In contrast, previous valence band ARPES data on WSe$_2$/WS$_2$ hetero bilayers differ qualitatively from the expected moiré mini-band structure~\cite{Stansbury:aa,Graham:2024aa,Xie:aa}. Similarly, recent experiments on twisted bilayer MoTe$_2$ show no signs of the predicted valence band replica and mini band formation for reasons that are not fully understood~\cite{Deng2025,Chen:2026aa}.

Here, we report the direct observation of valence band superlattice replicas in the $\Gamma$- and K-valleys of WSe$_2$/WS$_2$ moirés.
Our data is in good agreement with a multiorbital tight-binding model that simultaneously describes superlattice effects over the full Brillouin zone.
We show that this model, described in a complementary theoretical paper by Rossi~\ea~\cite{Rossi}, captures the salient aspects of the experimental spectral function over the full monolayer Brillouin zone and can be used to extract the amplitude and phase of the moir\'e potential.

\begin{figure*}[t]
  \centering   \includegraphics[width=0.95\textwidth]{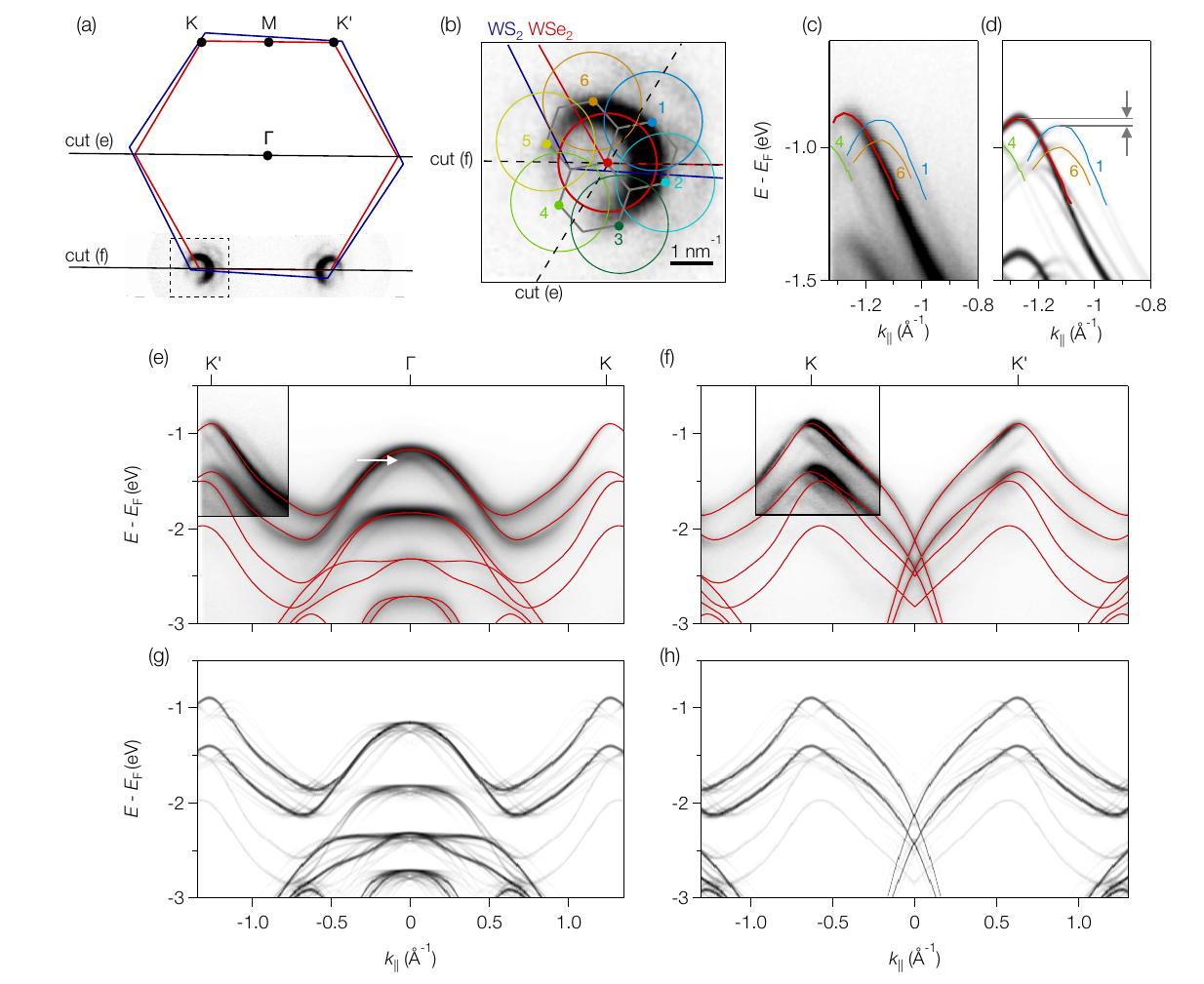}
  \caption[didascalia]{ 
  Electronic structure of a WSe$_2$/WS$_2$ heterobilayer in the unfolded Brillouin zone.
  (a) Reciprocal space of a WSe$_2$/WS$_2$ heterobilayer with a constant energy map (CEM) taken 0.1 eV below the K valence band maximum. 
  Black solid lines indicate the momentum cuts measured with ARPES. 
  (b) Close-up of the CEM in panel (a) within the dashed region. Gray lines describe the moir\'e BZ constructed around the $\mathbf{K}_{\mathrm{WSe_2}}$ point (red dot). 
  Colored dots are separated by a wavevector $\mathbf{G}^\text{moir\'e}_j$ from $\mathbf{K}_{\mathrm{WSe_2}}$. 
  Contours associated with different bands are color-coded. Replicas of the circular pocket centered at $\mathbf{K}_{\mathrm{WSe_2}}$ are numbered using the index $j$ of the associated moir\'e wavevector $\mathbf{G}_j^\text{moir\'e}$. 
  (c-d) Plots of the experimental and calculated dispersion, respectively, of the corresponding bands along the cut (e) direction.
  (e-f) ARPES energy $vs$ momentum data measured along the cuts indicated in panel (a). Red lines show the  tight-binding model for a homogeneous bilayer without the introduction of a moir\'e potential.
  A white arrow indicates the crossing point between moir\'e side bands.
  (g-h) Moiré spectral function calculations along the same paths shown in panel (e-f) obtained using $\bar{V}_{\Gamma} = 10.5 $~meV, $\phi_{\Gamma} = 175^{\circ}$ (from our analysis) and $\bar{V}_{\mathrm{K}}= 7.7 $~meV, $\phi_{\mathrm{K}} = 106^{\circ}$  (from Ref.~\cite{Rademaker:2022aa}, consistent with our analysis). The intensities are computed as the modulus of the projection of the eigenvectors onto plane wave states.
 }
  \label{fig2}
\end{figure*}

WSe$_2$/WS$_2$ heterobilayer samples have been fabricated using a dry transfer technique. The heterobilayers were placed on a 30 nm thick hBN substrate that provides structural and electronic decoupling and released on graphetized SiC. Here, we present results from 2 samples labeled S3 and S11.
Photoemission experiments were performed at the nano-ARPES beamline I05 of Diamond Light Source. Complementary $\mu$-spot low-energy electron diffraction (LEED) experiments were performed in the SPECS P90 based ESCHER system at Leiden University. Additional details on sample fabrication and experiments are given in the Supplementary Material (SM) \cite{supp}.

Moir\'e superlattices in WSe$_2$/WS$_2$ heterobilayers are defined by a combination of the monolayer lattice mismatch $r=(a_{\mathrm{WSe_2}} – a_{\mathrm{WS_2}}) / a_{\mathrm{WS_2}} \approx 4$~\% and the finite twist angle $\theta$.
The lattice constant is

\begin{equation}
    a_M=\frac{a_{\mathrm{WS_2}}\, a_{\mathrm{WSe_2}}}{\sqrt{{a_{\mathrm{WS_2}}^2+a_{\mathrm{WSe_2}}^2-2\,a_{\mathrm{WS_2}}\,a_{\mathrm{WSe_2}}\cos(\theta\mod{\pi/3})}}},
    \label{eq:a_moire}
\end{equation}
and varies slowly around $\theta=0^{\circ}$ (or 60$^{\circ}$), where $a_M\approx 8$~nm. 
In turn, the orientation $\eta$ of the moir\'e unit cell relative to orientation of the monolayer unit cell varies quickly with the twist angle:
\begin{equation}
\eta=\arctan\left(-\frac{a_{\mathrm{WSe2}}+a_{\mathrm{WS_2}}}{a_{\mathrm{WSe2}}-a_{\mathrm{WS2}}}\tan\frac{\theta}{2}\right),
    \label{eq:eta}
\end{equation}
which goes as $\theta/r$ for small twist angles (see SM for plots of Eqs.~\ref{eq:a_moire},\ref{eq:eta} \cite{supp}).

Fig.1(b) shows the AFM surface topography map of sample S3, which has a WSe$_2$ flake partially overlapping a WS$_2$ flake. This choice enables the independent investigation of the two WX$_2$ (X = S, Se) monolayers and the moiré bilayer regions with micrometer-resolved experimental probes.
The formation of a superlattice in the bilayer region of the two flakes is confirmed via $\mu$-focused low-energy electron diffraction experiments ($\mu$-LEED).
A representative LEED pattern measured on S3 with 30~eV beam energy is displayed in Fig.~\ref{fig1}(c). We observe two distinct sets of spots. The first one includes six bright first-order diffraction spots located near the edges of the detector image. They are produced by diffraction from the crystal lattice of the topmost WSe$_2$ layer. 
The second set, detected near the specular $(0,0)$ beam, is associated with the moiré super lattice emerging at the interface between the two WX$_2$ monolayers. 
Analyzing the LEED patterns, we determine periodicities $\mathrm{G}^\text{moir\'e}_{S3} = 1.2 \pm 0.1$~nm$^{-1}$
and $\mathrm{G}^\text{moir\'e}_{S11} = 1.45 \pm 0.1$~nm$^{-1}$ for samples S3 and S11, respectively.
Using Eq.~\ref{eq:a_moire}, we infer twist angles $\theta_{S3} = 1.8^{\circ} \pm 0.3^{\circ}$ and $\theta_{S11} = 2.8^{\circ}\pm 0.2^{\circ}$, consistent with the orientations $\eta_{S3}=18^{\circ}\pm 5^{\circ}$ and $\eta_{S11}=14^{\circ}\pm 5^{\circ}$ estimated from the orientation of the superlattice LEED spots (see red/cyan dashed lines in Fig.~\ref{fig1}(c) and Supplementary Fig.~3(a-b)).

We now turn our attention to the electronic structure of the WSe$_2$/WS$_2$ heterobilayer.  
Fig.~1(d,e) shows ARPES band dispersions along K-$\Gamma$ for the monolayer areas of sample S3. 
Consistent with earlier work, we find the monolayer valence band maxima at K and a band offset $\sim 0.5$~eV between WSe$_2$ and WS$_2$~\cite{Stansbury:aa}. 
Moving to the heterobilayer area (Fig.~1(f)), the VBM remains at K and aligns in energy with monolayer WSe$_2$, suggesting it derives primarily from WSe$_2$ K-states. 
In the $\Gamma$-valley, the main bands are modified more strongly. The local maximum is pushed to higher energies and the second valence band flattens considerably. These changes are well known from natural homobilayers \cite{Kuc:2011aa} and can thus be attributed to interlayer hybridization.

We use the data in Fig.~1(a-f) to constrain our tight-binding description of the moiré heterobilayer. 
Our starting point is the tight-binding model of monolayer TMDs derived by Fang~\ea{} from a Wannierization of DFT calculations~\cite{fang_ab_2015}.
This model includes 5 W $d$ orbitals and 3 $p$ orbitals for each of the 2 chalcogen sites, for a total of 11 orbitals. We first obtain optimized parameters for this model from a highly restricted fit of the experimental monolayer data, as detailed in Ref.~\cite{Rossi}.
Next, we model a spatially homogeneous bilayer (without moiré superlattice) by introducing nearest and next-nearest neighbor interlayer hoppings $w_{1,2}^{p_Z}$ and $w_{1,2}^{d_{z^2}}$
on the W $d_{z^2}$ and chalcogen $p_z$ orbitals (see SM \cite{supp} and Ref.~\cite{Rossi}). This accurately reproduces the characteristic modification of the band structure near $\Gamma$, as shown in Fig.~1(g), where we color-code the layer projections of the eigenstates to highlight the momentum dependence of the orbital hybridization.

Clearly, the ARPES spectrum on the bilayer region reveals additional side-bands that are not predicted by this simple model of a homogeneous bilayer.
We resolve similar features in the data acquired on both samples S3 and S11.
In the following, we will discuss them using data from S11. For the comparison with S3 we refer to the SM \cite{supp}.

Side-bands are hallmarks of competing potentials with different periodicities \cite{Voit:2000aa}.
They may appear in an ARPES spectrum from either backfolding of the initial state, or from final state diffraction. The two physically distinct effects can be distinguished from the polarization or energy dependence of the photoemission matrix elements. As shown in SM \cite{supp}, we find a marked dependence of the relative spectral weights of main and side bands on the light polarization. This is a clear signature of a different orbital character of main and side bands and thus of an initial state effect.
It is compelling to attribute the side bands to backfolding of the initial state under the presence of the moir\'e potential.

The energies and momenta of the side-bands require some attention.
Fig.~\ref{fig2}(a) shows a sketch of the two monolayer BZs and the two paths in momentum space probed with ARPES. 
The corresponding spectra are shown in Fig.~\ref{fig2}(e) and (f).
In both cuts, we resolve side-bands of the $\Gamma$ and the K-valleys with spectral weight extending over much of the Brillouin zone. 
The side-bands appear as copies of the most intense bands displaced by momenta close to, but slightly different from $\mathrm{G}^\text{moir\'e}$ and they present a small offset in energy (see Figs.~\ref{fig2}(c-d)).
This behavior can be traced back to the rotation of the moiré mini-Brillouin zone.
Fig.~\ref{fig2}(b) shows an ARPES constant energy map taken $\approx 100$~meV below the K point valence band maximum. 
A central circular contour derived from the topmost monolayer WSe$_2$ band is  surrounded  by six first-order replicas centered at $\mathbf{{k}}_j = \mathbf{K}_{\mathrm{WSe_2}} + \mathbf{G}^\text{moir\'e}_j$ ($j=1,..,6$), albeit the intensities of some of the replica features are strongly suppressed by matrix element effects that are reminiscent of what is observed in untwisted bilayer TMDs \cite{Rostami:2019aa}.
Similar features are visible also near the K' point in Fig.~\ref{fig2}(a).
The moir\'e BZ constructed with the moir\'e wave vectors $\mathbf{G}^\text{moir\'e}$ (indicated in gray in Fig.~\ref{fig2}(b)) is rotated by $\eta\approx11^{\circ}$ with respect to the WSe$_2$ BZ (in red), consistent with what is obtained from Eq.~\ref{eq:eta} using $\theta_{S11} = 2.8^{\circ}$, from the $\mu$LEED data. This alignment is such that the momentum cuts displayed in the ARPES image plots of Fig.~\ref{fig2}(e) and (f) are not high-symmetry paths for the moir\'e BZ. Therefore, main and side-bands are measured at inequivalent wave vectors of the moir\'e BZ, where they have different energies.
We illustrate this behavior in Fig.~2(b-d) by color coding the main and $j^{th}$-replica bands near K observed in experiment.

Our observation of moiré side bands over the entire Brillouin zone calls for a model that simultaneously describes the $\Gamma$- and K-valley.
To this end, we combine the tight-binding model for the untwisted bilayer described above with an orbital dependent 'continuum model' approximation of the moir\'e structure.
The moiré potential of the continuum model must be real and $C_3$ symmetric \cite{Rademaker:2022aa}. Keeping only the first harmonic, it can thus be written with 2 real parameters per orbital, $\bar{V}_n$ and $\phi_n$ , as:
\begin{equation}
    V_n(\mathbf{r})=\sum_{j=1}^6\bar{V}_n e^{i(\mathbf{G}_j^\text{moir\'e}\cdot\mathbf{r}\pm\phi_n)},
    \label{eq:V_moire}
\end{equation}
where the subscript $n$ denotes the orbital and where the phase $\phi_n$ is alternating its sign with increasing $j$.
The orbital dependence is included to account for the different sensitivity of the eigenstates to the structural rearrangement induced by the superlattice.
The potential $V(\mathbf{r})$ respects the periodicity defined by the moiré reciprocal lattice vectors $\mathbf{G}^\text{moir\'e}$, but may have an emerging symmetry -- controlled by the phase $\phi$ -- that differs from the lattice.


\begin{figure*}[t]
  \centering   \includegraphics[width=1\textwidth]{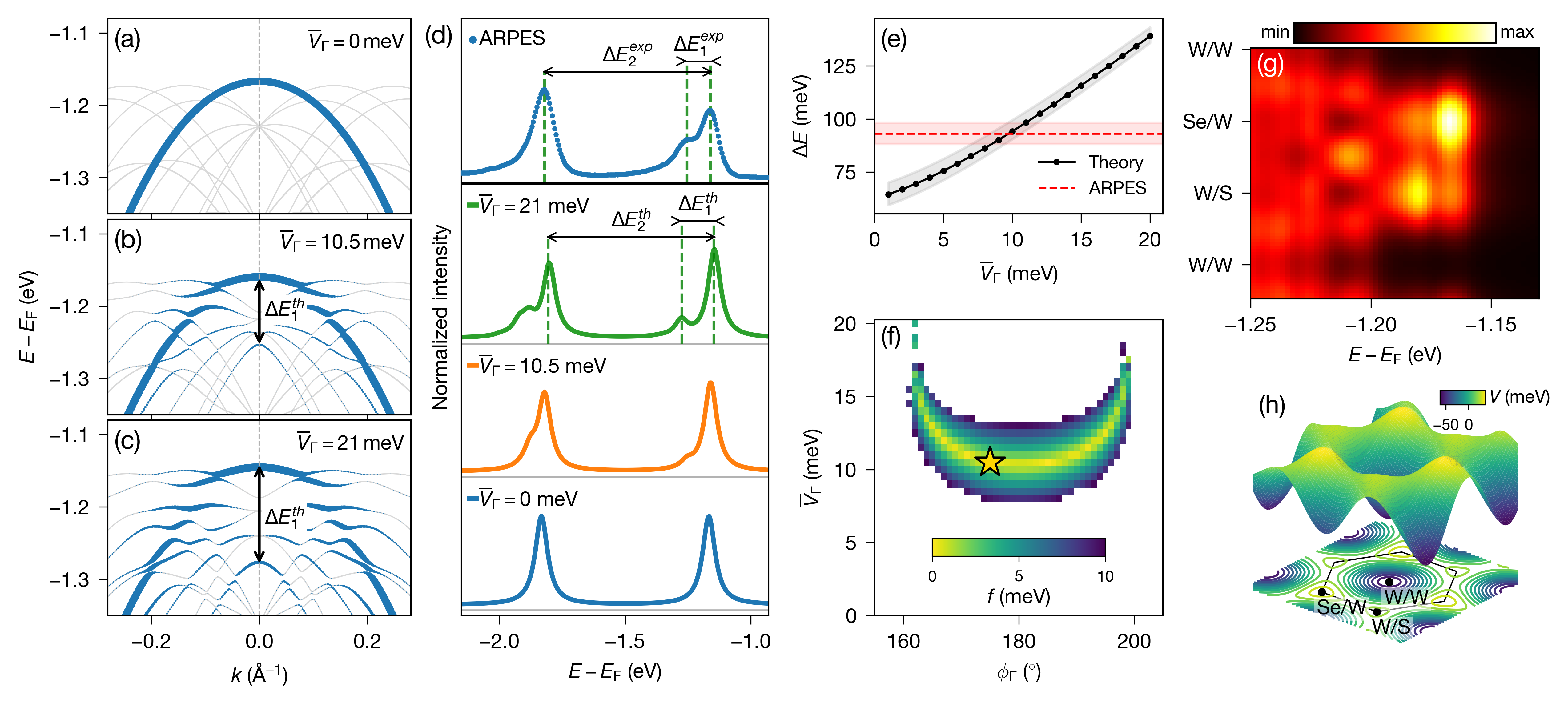}
  \caption[didascalia]{Moir\'e potential parameters estimation.  
  (a-c) Calculated band structure (grey) and spectral weights (blue dots) for WSe$_2$/WS$_2$ $\Gamma$ valley for a moir\'e potential with amplitude $\bar{V}_{\Gamma} = 0,10.5$ and $21$~meV and $\phi_{\Gamma} = 180^{\circ}$.
  (d) Experimental energy distribution curve measured at $\Gamma$ for sample S11 (markers) 
  and theoretical spectral functions at $\Gamma$ (lines), computed using our model and the moir\'e potential parameters $\bar{V}_{\Gamma} = 0,10.5$ and $21$~meV and $\phi_{\Gamma} = 180^{\circ}$.
  (e) Comparison between the experimental distance $\Delta {E}_1^{exp}$ (red line) and the theoretical distance $\Delta {E}_1^{th}$ (black markers) computed for a range of potential amplitudes $\bar{V}_{\Gamma}$, for $\phi_{\Gamma} = 180^{\circ}$. The shaded areas indicate the corresponding confidence intervals. For the theory, the area is limited by the distances computed for $\theta = 2.6^{\circ}$ and $3^{\circ}$.
  (f) Plot of the function $f \ vs \ \bar{V}_{\Gamma}$ and $\phi_{\Gamma}$. 
  (g-h) Local density of states computed along a straight line across the indicated high-symmetry stacking regions, as labeled in Fig.~\ref{fig1}(a), and a plot of the moir\'e potential function, respectively for $\bar{V}_{\Gamma} = 10.5 $~meV and $\phi_{\Gamma} = 175^{\circ}$ -- values marked with a star in panel (f). 
  }
  \label{fig3}
\end{figure*}

For a visual comparison to experiment, we compute eigenvalues and spectral weights via projection of the eigenstates onto plane wave final states. We further reduce the spectral weight of the bottom WS$_2$ layer by multiplying the weights of its orbitals by a factor 0.1 to account for the limited escape depth of photoelectrons, and apply a Gaussian broadening in energy and momentum of $15$~meV / $0.005$~\AA$^{-1}$ to better discern side-bands.
Model spectral functions with optimized parameters are shown in Fig.~\ref{fig2}(g)-(h), and show good agreement with the experimental data. 

Systematically varying moiré potential parameters, we find that using two sets of values, \{$\bar{V}_{\Gamma}$, ${\phi}_{\Gamma}$\} applied to $n = ({p_z, d_{z^2}})$, and \{$\bar{V}_{\mathrm{K}}$, ${\phi}_{\mathrm{K}}$\} applied to $n = (p_x,p_y,d_{xy},d_{x^2-y^2})$, is sufficient to reproduce the valence band replica observed in experiment. Further differentiating the orbital moiré potentials $\bar{V}_n$ has a minor effect on the spectral function only.

The most evident observables of the model that are accessible to ARPES are the super lattice band gaps and the spectral weights of the side bands. However, in the present case, these quantities are not sufficient to reliably estimate the moiré potential. 
Despite a significant improvement in data quality over previous ARPES studies on WSe$_2$/WS$_2$, we do not directly resolve super lattice band gaps. This hints at a surprisingly weak moiré potential. 
As shown in our complementary theoretical study, band gaps in a generic hexagonal model scale as $\Delta~\sim 2.6\bar{V}$~\cite{Rossi}. 
Quantifying the superlattice gaps in the $\Gamma$-valley is difficult because the high intensity of the main band masks the replica near their avoided crossing. A more favorable situation is found in the K'-valley, where, under the experimental conditions used in Fig.~2(f), the intensities of main and $j=2$ replica bands are comparable.
A quantitative analysis of this avoided crossing (see SM \cite{supp}) gives an upper limit of the gap of $\sim 35$~meV and thus $\bar{V}_{\mathrm{K}}<14$~meV.

The spectral weights of side bands scale as $\bar{V}^2$. However, they also depend on photoemission matrix elements, not included in our model. 
Indeed, our data in Fig.~2(f) shows a marked asymmetry of the main band intensity around K. This results in spectral weight ratios of main and $j^{th}$ side band of $\sim 0.4$ ($j=2$) and $\lesssim 0.1$ ($j=5$) near the K point. Equally strong intensity variations are found with circular polarization (see SM \cite{supp}).
Such marked variations with polarization render a quantitative analysis of weights highly model dependent.
We thus refrain from drawing conclusions based on the evaluation of spectral intensities. 

One of the most striking features in our data is the crossing point between the six first-order moir\'e replicas of the $\Gamma$-valley indicated by a white arrow in Fig.~2(e). To first order, the energy of this crossing is given by the effective mass and super lattice periodicity. Yet, it also turns out to be highly sensitive to the moiré potential and phase.
Fig.~3(a) shows model calculations of the $\Gamma$-valley for moiré potentials $\bar{V}_{\Gamma}=0$, 10.5 and 21~meV and $\phi_{\Gamma}=180^{\circ}$. 
For vanishing $\bar{V}_{\Gamma}$ all spectral weight (blue dots) goes to the main band.
Increasing $\bar{V}_{\Gamma}$, some of the six branches disconnect from the intersection point and shift in energy. Simultaneously, one of them acquires most of the spectral weight. 
Tracking the splitting $\Delta E_1$ of this branch from the main band as a function of the moiré potential $\bar{V}_{\Gamma}$ reveals a steep slope $\alpha\sim3.9$ near $\bar{V}_{\Gamma} = 10$~meV (Fig.3(e)), consistent with the analysis in Ref.~\cite{Rossi}. This renders $\Delta E_1$ a sensitive proxy for the magnitude of the moir\'e potential.

From fits to the experimental energy distribution curve at $\Gamma$, we obtain $\Delta E_1^{\mathrm{exp}}=93\pm 5$~meV.
Comparing with Fig.~3(e), calculated for a fixed phase $\phi_{\Gamma}=180^{\circ}$, this gives a first estimate $\bar{V}_{\Gamma}\approx 10$~meV. 
The accuracy of this estimate requires some attention. We identify 3 relevant contributions. First, $\Delta E_1$ scales as $a_M^{-2}$ and thus depends through Eq.~\ref{eq:a_moire} on the twist angle $\theta$. For the twist angle $\theta_{S11} = 2.8^{\circ}\pm 0.2^{\circ}$, this translates in an uncertainty 
$\Delta V_{\Gamma}\approx\frac{2 \Delta E_1}{a_M\alpha}\frac{\partial a_M}{\partial \theta}\Delta\theta\approx 1.9$~meV.
Second, the experimental uncertainty in the determination of $\Delta E_1$ contributes a further $\Delta(\Delta E_1)/\alpha\approx 1.3$~meV for a combined error of $\Delta V_{\Gamma}\approx 2.3$~meV.
Finally, our model calculations reveal a non-trivial dependence of $\Delta E_1$ on the phase \phiG~\cite{Rossi}.

Studying the 2D parameter space \{$\bar{V}_{\Gamma},\phi_{\Gamma}$\} defining the moiré potential, we first notice that the phase further affects the bonding - antibonding splitting $\Delta E_2$ defined in Fig.~3(d).
We quantify the vicinity of model and experiment in the full 2D parameter space \{$\bar{V}_{\Gamma},\phi_{\Gamma}$\} by computing a function $f = \sum_i [\Delta {E}_{i}^{th}(\bar{V}_{\Gamma},\phi_{\Gamma}) - \Delta {E}_{i}^{exp}]$, with $i=1,2$. 
This reveals good agreement along a short line in parameter space extending from $\phi_{\Gamma} = 165 - 195^{\circ}$ (modulo $120^{\circ}$), with $\bar{V}_{\Gamma}$ varying from $\approx 9-14$~meV (Fig.~3(f)). 
A more comprehensive error analysis is presented in SM \cite{supp}.
For phases $\phi_{\Gamma}$ deviating more strongly from $180^{\circ}$, the spectral weight carrying side-band changes and we find no solution in reasonable agreement with the data.

From our full 2D analysis, we obtain $\bar{V}_{\Gamma} = 10.5 ^{+4.7}_{-3.7}$~meV, $\phi_{\Gamma} = 180\pm 15^{\circ}$ (modulo $120^{\circ}$) for sample S11, and 
$\bar{V}_{\Gamma} = 11.5 ^{+ 5.7}_{-4.7}$~meV, $\phi_{\Gamma} = 180\pm 15^{\circ}$ for S3.
The good agreement between samples and the consistency with the first estimate obtained from Fig.~3(e) confirm the robustness of our analysis.
Our methodology is less reliable for the K-valley, primarily because the light effective mass at K markedly increases the error contribution from the twist angle uncertainty.
For this reason, we presently can only give a lower bound of the moiré potential of $\bar{V}_{\mathrm{K}}\gtrsim 5$~meV and an indicative phase $\phi_{\mathrm{K}} = 120\pm 30^{\circ}$ (see SM \cite{supp}). Together with the upper bound from the absence of clear superlattice gaps, this gives a range of $\bar{V}_{\mathrm{K}} = 5 - 14$~meV.

When comparing moiré potentials, it is important to distinguish $\bar{V}$ and peak-to-peak depth $V_{pp}$ of the potential. Eq.~\ref{eq:V_moire} implies $V_{pp}\sim 9 \bar{V}$ for $\phi_{\Gamma} =  180^{\circ}$ and  $\phi_{\mathrm{K}} =  120^{\circ}$. Indeed, with the above values for sample S11, we find peak-to-peak depths of 95~meV and $45$ -- $126$~meV for the $\Gamma$- and K valleys, respectively. 
The latter is consistent with STM work~\cite{Li:2021aa}, and with DFT calculations that report peak-to-peak values ranging from 80 -- 150 meV~\cite{hhdc-yb5s, Zhang:2020ab}. Similar numbers (14 -- 130 meV) are predicted for other TMD heterobilayers~\cite{Wu:2017aa,Wu:2018ab,Wu:2018aa}. 
In turn, the $\Gamma$-valley moiré potential found here for WSe$_2$/WS$_2$ is about 4 times smaller than experimental estimates and theory predictions for twisted homobilayers with comparable moiré lattice constant~\cite{Gatti:2023aa,Angeli:2021aa}. We tentatively attribute this to the substantial band offsets in WSe$_2$/WS$_2$ which reduce interlayer hybridization.

Our model gives identical band structures and spectral weights for $\phi_{\Gamma}=60^{\circ}$, $180^{\circ}$, and $300^{\circ}$, which thus cannot be distinguished with the methodology introduced here.
However, they can be distinguished in STM. The 3 phases correspond to different orientations of the moiré potential with maxima at the W/W and Se/W sites of the moiré unit cell for $\phi_{\Gamma} = 60^{\circ}$, at the W/S and Se/W sites for $\phi_{\Gamma} = 180^{\circ}$, and at the W/S and W/W sites for $\phi_{\Gamma} = 300^{\circ}$.
These maxima localize holes near the valence band edge.
Recent STM measurements \cite{Li:2021aa} on a WSe$_2$/WS$_2$ sample reported a LDOS peaking at the W/S and Se/W sites, pinning the phase near $\phi_{\Gamma} = 180^{\circ}$. 
Interestingly, these STM data reveal a slight imbalance in the LDOS distribution which shows a larger value at the Se/W site, compared to the W/S site. This aspect can be accounted for in our model by reducing $\phi_{\Gamma}$ few degrees below $180^{\circ}$, which lifts the degeneracy of the two nonequivalent maxima, as shown in Fig.~3(h), where we plot the moiré potential for $\phi_{\Gamma}=175^{\circ}$. Indeed, the LDOS computed within our model for this potential is in good agreement with the STM data of Ref.~\cite{Li:2021aa}.
Guided by this comparison, we believe that the most appropriate set of moir\'e potential parameters for the investigated WSe$_2$/WS$_2$ sample is $\bar{V}_{\Gamma} = 10.5$~meV and $\phi_{\Gamma} \approx 175^{\circ}$.

In conclusion, we report the experimental observation of multiple moiré replica in the valence band of WSe$_2$/WS$_2$. We introduce a model that simultaneously describes $\Gamma$- and K-valleys and that reproduces the energies and momenta of the experimentally observed side-bands over the entire large Brillouin zone of the monolayers. A quantitative comparison of model and data with a new methodology gives a $\Gamma$-valley moiré potential that is comparable to DFT predictions for the K-valley but significantly smaller than in the $\Gamma$-valley of homobilayers.
These results allow for an increasingly realistic description of semiconductor moiré band structures and extend it to the more general, heterogeneous case.

\begin{acknowledgments}
This work was supported by the Swiss National Science Foundation (SNSF) under grants 184998, 215548, 178891.
We acknowledge support by the Foundation for the University of Geneva.
We thank Nicolas Ubrig for support in developing the fabrication technique.
We acknowledge Diamond Light Source for time on Beamline I05-1 under Proposals SI29930-1 and SI31915-1.
\end{acknowledgments}

G.G., J.I., A.T. and F.B. conceived the experiment; J.I. and G.G. fabricated devices for this project with the help of S.M. and support from I.G.-L. and A.M.; G.G., J.I., M.S.,S.M. and Y.A. performed the ARPES measurements, with the support from T.K.K., M.D.W. and C.C.; P.N. and S.J.vdM. performed the LEED experiments; G.G. and D.R. analyzed the data using the theoretical model developed by D.R., with inputs from L.R. and F.B.; the manuscript was drafted by G.G., with theory support from D.R. and updated by A.T. and F.B.; all authors contributed to the discussion of the results.

\bibliography{WSe2WS2_biblio}

\end{document}